\documentclass[11pt, a4paper, reqno]{amsart}
\usepackage[a4paper, margin=2.3cm]{geometry}
\usepackage{amsmath, amssymb}
\usepackage{xcolor}
\usepackage{tikz}
\usepackage{float}
\usetikzlibrary{arrows.meta, fit, backgrounds, calc}
\usepackage{hyperref}

\hypersetup{
  colorlinks=true,
  linkcolor=blue,
  citecolor=blue,
  urlcolor=blue
}

\newcommand{\Prb}{\mathbb{P}}
\newcommand{\E}{\mathbb{E}}
\newcommand{\F}{\mathbb{F}}
\newcommand{\C}{\mathcal{C}}

\newcommand{\Pois}{\mathrm{Poisson}}
\newcommand{\supp}{\operatorname{supp}}
\newcommand{\wt}{\operatorname{wt}}
\newcommand{\rank}{\operatorname{rank}}
\newcommand{\rowspace}{\operatorname{rowspace}}
\newcommand{\Span}{\operatorname{Span}}

\theoremstyle{plain}
\newtheorem{theorem}{Theorem}
\newtheorem{corollary}{Corollary}
\newtheorem{lemma}{Lemma}
\newtheorem{proposition}{Proposition}
\theoremstyle{definition}
\newtheorem{definition}{Definition}
\theoremstyle{remark}
\newtheorem{remark}{Remark}

\makeatletter
\def\subsection{\@startsection{subsection}{2}%
  \z@{-.6\linespacing\@plus-.4\linespacing}{.35\linespacing}%
  {\normalfont\bfseries}}
\def\subsubsection{\@startsection{subsubsection}{3}%
  \z@{-.45\linespacing\@plus-.25\linespacing}{.25\linespacing}%
  {\normalfont\itshape\bfseries}}
\makeatother

\title[MDS Probability of a Random Linear Code]{The MDS Probability of a Random Linear Code at Every Rate}
\author{Jing Qiu}
\address{School of Mathematics and Statistics, Hubei University, Wuhan 430062, China}
\email{jingqiu0202@163.com}
\subjclass[2020]{94B05, 60F05, 15B52}
\keywords{Information sets, MDS codes, minimal codewords, Poisson approximation, random linear codes, super-regular matrices}

\begin{document}

\begin{abstract}
For a prime power $q$ and integers $1\le k<n$, let $\mathcal{C}$ be an $[n,k]$ linear code chosen uniformly at random from all $k$-dimensional subspaces of $\F_q^n$. Suppose that $n\to\infty$ and $\binom{n}{k}/q\to\lambda\in(0,\infty)$. We prove that the number of non-information sets of $\mathcal{C}$ converges in distribution to $\mathrm{Poisson}(\lambda)$. Equivalently, for every fixed integer $j\ge 0$, the probability that $\mathcal{C}$ has $j$ non-information sets tends to $e^{-\lambda}\lambda^j/j!$. Setting $j=0$ shows that $\mathcal{C}$ is maximum distance separable (MDS) with probability tending to $e^{-\lambda}$, resolving a conjecture of Appuswamy et al.\ across all code rates. The proof uses normalized minimal codewords of weight $k$ in the kernel of a uniformly random $k\times n$ matrix over $\F_q$ and controls their dependence through the dimension of their span. As a corollary, the number of singular square submatrices of a uniformly random $k\times(n-k)$ matrix over $\F_q$ converges in distribution to $\mathrm{Poisson}(\lambda)$. For $n=2k$, this also settles the conjecture of Appuswamy et al.\ that a uniformly random $k\times k$ matrix is super-regular with probability tending to $e^{-\lambda}$ when $\binom{2k}{k}/q\to\lambda\in(0,\infty)$ (equivalently, $e^{-\gamma/\sqrt{\pi}}$ when $4^k/(q\sqrt{k})\to\gamma\in(0,\infty)$).
\end{abstract}

\maketitle
\pagestyle{plain}

\section{Introduction}\label{sec:intro}
Let $q$ be a prime power and let $\F_q$ be the finite field of order $q$. By the Singleton bound~\cite{singleton1964}, an $[n,k]$ linear code $\mathcal{C}$ over $\F_q$ has minimum Hamming distance at most $n-k+1$. Codes attaining equality are called maximum distance separable (MDS). An $[n,k]$ linear code $\mathcal{C}$ is MDS if and only if every $k$-subset of coordinates is an information set, meaning that every $k\times k$ submatrix of a generator matrix is nonsingular. For a generator matrix in systematic form $[I_k \mid A]$, where $I_k$ is the $k\times k$ identity matrix, $\mathcal{C}$ is MDS if and only if every square submatrix of the $k\times(n-k)$ matrix $A$ is nonsingular~\cite[Ch.~11]{macwilliams1977}. Such matrices $A$ are called super-regular and are used in algebraic constructions of MDS codes~\cite{roth1989}.
Whereas classical problems such as the MDS conjecture ask for the smallest field size $q$ admitting an $[n,k]$ MDS code, a probabilistic counterpart asks how large $q$ must be for a uniformly random $[n,k]$ linear code over $\F_q$ to be MDS. A uniformly random $k\times k$ matrix over $\F_q$ is singular with probability asymptotic to $1/q$ as $q\to\infty$. Because a $k\times n$ generator matrix has $\binom{n}{k}$ such submatrices, the expected number of singular $k\times k$ submatrices is asymptotic to $\binom{n}{k}/q$. This calculation suggests a threshold at $q\approx\binom{n}{k}$, although proving it requires controlling the dependencies among these submatrices.
For a uniformly random $[n,k]$ linear code $\mathcal{C}$ over $\F_q$, the implication $\Prb(\mathcal{C}\text{ is MDS})\to 1$ when $\binom{n}{k}/q\to 0$ was known~\cite{ghorpade2001,appuswamy2026}. Appuswamy et al.~\cite{appuswamy2026} proved the converse for $n,q,k\to\infty$: $\Prb(\mathcal{C}\text{ is MDS})\to 0$ whenever $\binom{n}{k}/q\to\infty$. For a uniformly random $k\times k$ matrix $A$, this yields the threshold at $q\approx 4^k/\sqrt{k}$, with $\Prb(A\text{ is super-regular})$ tending to $1$ if $4^k/(q\sqrt{k})\to 0$ and to $0$ if $4^k/(q\sqrt{k})\to\infty$. When $\binom{n}{k}/q\to\lambda\in(0,\infty)$, they further proved $\Prb(\mathcal{C}\text{ is MDS})\to e^{-\lambda}$ under $k/n\to 0$ (including when $k$ is bounded), and noted that the condition can be replaced by $k/n\to 1$ by a similar argument~\cite{appuswamy2026}.
The proof of the limit $\Prb(\mathcal{C}\text{ is MDS})\to e^{-\lambda}$ in~\cite{appuswamy2026} uses the Chen--Stein method~\cite{chen1975,arratia1989}, assigning each $k$-subset a dependency neighborhood of relative size $k/n$. As noted in~\cite{appuswamy2026}, this neighborhood choice does not extend directly when $k/n$ stays bounded away from $0$ and $1$. They therefore conjectured that the same limit holds for random $k\times k$ matrices and, more generally, that the restriction $k/n\to 0$ can be removed for all code rates~\cite{appuswamy2026}. The minimum distance distribution of random linear codes over a fixed finite field has also been studied via Poisson and independent-binomial approximations~\cite{kopyttsev2016,hao2022}. By contrast, when $\binom{n}{k}/q\to\lambda\in(0,\infty)$ at positive rate $k/n$, the field size $q\sim\binom{n}{k}/\lambda$ grows exponentially in $n$.

To bypass the restriction $k/n\to 0$, we work with an unconstrained random $k\times n$ matrix $G$ and count normalized minimal codewords of weight $k$ in $\ker(G)$ instead of counting non-information sets directly. This avoids the zero-column blowup of higher factorial moments and enables the factorial-moment criterion via a partition by span dimension $h$. An ordered $r$-tuple of linearly independent vectors is contained in $\ker(G)$ with exact probability $q^{-kr}$ for an unconstrained random matrix $G$. For dependent tuples ($2\le h<r$), the $q$-independent bound $\binom{hk}{h-1}$ on the number of normalized minimal codewords in a subspace spanned by $h$ weight-$k$ vectors, together with the bound $O(k^{-\nu}n^{-1})$ on exceptional $h$-tuples for every fixed integer $\nu\ge 0$, makes the dependent contribution vanish uniformly across $1\le k\le n/2$.

In this paper, we determine the limiting MDS probability and non-information-set distribution of random linear codes for all $1\le k<n$, resolving the conjectures of~\cite{appuswamy2026}. Our main results are as follows:
\begin{itemize}
\item We prove that as $n\to\infty$ with $\binom{n}{k}/q\to\lambda\in(0,\infty)$, the number of non-information sets of a uniformly random $[n,k]$ linear code converges in distribution to $\mathrm{Poisson}(\lambda)$. Setting the count to zero extends the MDS limit $e^{-\lambda}$ of~\cite{appuswamy2026} to all rates $1\le k<n$ and resolves their conjecture.
\item We deduce that the number of singular square submatrices of a uniformly random $k\times(n-k)$ matrix $A$ converges in distribution to $\mathrm{Poisson}(\lambda)$. In particular, for $n=2k$, this yields $\Prb(A\text{ is super-regular})\to e^{-\lambda}$ when $\binom{2k}{k}/q\to\lambda\in(0,\infty)$ (see Remark~\ref{rem:square} for the $4^k/(q\sqrt{k})$ scaling), settling the conjecture for random $k\times k$ matrices~\cite{appuswamy2026}.
\end{itemize}

The remainder of this paper is organized as follows. Section~\ref{sec:prelim} fixes notation and presents the coding-theory and probability preliminaries. Section~\ref{sec:main_overview} states the main results and outlines the proof. Section~\ref{sec:proofs} proves the main results. Section~\ref{sec:conclusion} concludes the paper.

\section{Preliminaries}\label{sec:prelim}
Unless stated otherwise, we adopt the following notation throughout the paper:
\begin{itemize}
\item $\F_q$ and $\F_q^*$: the finite field of prime-power order $q$ and its multiplicative group $\F_q^*=\F_q\setminus\{0\}$.
\item $[n]$ and $\binom{\mathcal{K}}{t}$: the index set $\{1,\ldots,n\}$ for a positive integer $n$, and the family of all $t$-element subsets of a finite set $\mathcal{K}$ ($t\ge 0$).
\item $\supp(x)$ and $\wt(x)$: the support $\{i\in[s]:x_i\ne 0\}$ and Hamming weight $|\supp(x)|$ of a row vector $x=(x_1,\ldots,x_s)\in\F_q^s$ ($s\ge 1$).
\item $V_S$: the subspace $\{x\in\F_q^n:\supp(x)\subseteq S\}$ of vectors supported on a subset $S\subseteq[n]$.
\item $G_S$, $\rowspace(G)$, $\ker(G)$, and $I_k$: for a matrix $G$ with $n$ columns, the submatrix $G_S$ formed by the columns indexed by $S\subseteq[n]$, its row space $\rowspace(G)$, and its right kernel $\ker(G)=\{x\in\F_q^n:Gx^\top=0\}$. The matrix $I_k$ is the $k\times k$ identity matrix.
\item $\mathcal{C}$, $\mathcal{C}^\perp$, and $d(\mathcal{D})$: an $[n,k]$ linear code $\mathcal{C}\subseteq\F_q^n$ (a $k$-dimensional subspace), its dual code $\mathcal{C}^\perp=\{x\in\F_q^n:xy^\top=0\text{ for all }y\in\mathcal{C}\}$, and the minimum distance $d(\mathcal{D})=\min\{\wt(c):c\in\mathcal{D}\setminus\{0\}\}$ of a nonzero subspace $\mathcal{D}\subseteq\F_q^n$.
\item $\Prb(\cdot)$, $\E[\cdot]$, and $K^c$: probability, expectation, and the complement of an event $K$.
\item $o(\cdot)$, $O(\cdot)$, $\sim$, and $\asymp$: for $f(n)$ and $g(n)>0$ as $n\to\infty$, $f=o(g)$ means $f/g\to 0$, $f=O(g)$ means $|f|\le Cg$, $f\sim g$ means $f/g\to 1$, and $f\asymp g$ means $cg\le f\le Cg$ for constants $0<c\le C$ and all large $n$ (subscripts mark constant dependencies).
\end{itemize}

\subsection{Linear Codes and Minimal Codewords}\label{sec:codes_min}
For an $[n,k]$ linear code $\mathcal{C}\subseteq\F_q^n$ with $1\le k<n$, a $k$-subset $S\subseteq[n]$ is an \emph{information set} of $\mathcal{C}$ if $\rank(G_S)=k$ for any generator matrix $G$ of $\mathcal{C}$. Up to coordinate permutation, $\mathcal{C}$ admits a generator matrix in systematic form $[I_k\mid A]$ with $A\in\F_q^{k\times(n-k)}$. A matrix over $\F_q$ is \emph{super-regular} if every nonempty square submatrix of it is nonsingular.

\begin{lemma}\label{lem:mds_dual}
Let $\mathcal{C}\subseteq\F_q^n$ be an $[n,k]$ linear code over $\F_q$ with $1\le k<n$.
\begin{enumerate}
\item[(a)] \cite{macwilliams1977} The code $\mathcal{C}$ is MDS if and only if every $k$-subset of $[n]$ is an information set of $\mathcal{C}$.
\item[(b)] A $k$-subset $S\subseteq[n]$ is an information set of $\mathcal{C}$ if and only if $[n]\setminus S$ is an information set of $\mathcal{C}^\perp$.
\end{enumerate}
\end{lemma}
\begin{proof}
Part~(a) is standard~\cite[Ch.~11]{macwilliams1977}. For~(b), permute coordinates so that $S=[k]$. If $S$ is an information set of $\mathcal{C}$, then $\mathcal{C}$ has a generator matrix $[I_k\mid A]$ with $A\in\F_q^{k\times(n-k)}$, and $[-A^\top\mid I_{n-k}]$ is a generator matrix of $\mathcal{C}^\perp$. Thus $[n]\setminus S$ is an information set of $\mathcal{C}^\perp$. Applying this implication to $\mathcal{C}^\perp$ and using $(\mathcal{C}^\perp)^\perp=\mathcal{C}$ proves the converse.
\end{proof}

\begin{definition}\label{def:minimal}
A nonzero vector $x\in\F_q^n$ is \emph{normalized} if its first nonzero coordinate equals~$1$. Every $1$-dimensional subspace of $\F_q^n$ contains a unique normalized vector. For a subspace $\mathcal{D}\subseteq\F_q^n$, a nonzero vector $c\in\mathcal{D}$ is a \emph{minimal codeword} (or \emph{minimal}) in $\mathcal{D}$~\cite{ashikhmin1998} if $\mathcal{D}$ contains no nonzero vector $c'$ with $\supp(c')\subsetneq\supp(c)$.
\end{definition}

The next lemma characterizes minimal codewords in terms of coordinate subspaces. It implies that each support determines at most one normalized minimal codeword and will also be used later to bound the number of minimal codewords in a subspace.

\begin{lemma}\label{lem:min_char}
Let $\mathcal{D}\subseteq\F_q^n$ be a subspace. A nonzero vector $c\in\mathcal{D}$ is minimal in $\mathcal{D}$ if and only if
\begin{equation}\label{eq:min_char}
\mathcal{D}\cap V_{\supp(c)} = \Span_{\F_q}\{c\}.
\end{equation}
In particular, each subset $S\subseteq[n]$ supports at most one normalized minimal codeword of $\mathcal{D}$.
\end{lemma}
\begin{proof}
If $\dim_{\F_q}(\mathcal{D}\cap V_{\supp(c)})\ge 2$, choose $c'\in(\mathcal{D}\cap V_{\supp(c)})\setminus\Span_{\F_q}\{c\}$ and $i\in\supp(c')\subseteq\supp(c)$. Then $c''=c'-(c'_i/c_i)c\in\mathcal{D}$ is nonzero and satisfies $\supp(c'')\subseteq\supp(c)\setminus\{i\}\subsetneq\supp(c)$, contradicting minimality of $c$. Conversely, if~\eqref{eq:min_char} holds, every nonzero $c'\in\mathcal{D}\cap V_{\supp(c)}$ is a nonzero scalar multiple of $c$. Hence $\supp(c')=\supp(c)$, and $c$ is minimal in $\mathcal{D}$. Uniqueness of the normalized minimal codeword supported on $S$ also follows from~\eqref{eq:min_char}.
\end{proof}

\subsection{Poisson Convergence and Random Matrices}\label{sec:poisson_randmat}
\begin{definition}\label{def:poisson}
Let $\lambda\in(0,\infty)$.
\begin{enumerate}
\item[(a)] A nonnegative integer-valued random variable follows the \emph{Poisson distribution} with mean $\lambda$, denoted $\mathrm{Poisson}(\lambda)$, if it takes each integer value $j\ge 0$ with probability $e^{-\lambda}\lambda^j/j!$. A sequence of nonnegative integer-valued random variables $Y_n$ \emph{converges in distribution} to $\mathrm{Poisson}(\lambda)$, written $Y_n\xrightarrow{d}\mathrm{Poisson}(\lambda)$, if $\Prb(Y_n=j)\to e^{-\lambda}\lambda^j/j!$ as $n\to\infty$ for every fixed integer $j\ge 0$.
\item[(b)] For integers $x,r\ge 0$, the $r$-th \emph{falling factorial} is $(x)_r=x(x-1)\cdots(x-r+1)$, with $(x)_0=1$ and $\binom{x}{r}=(x)_r/r!$ (which vanishes for $r>x$). For a nonnegative integer-valued random variable $Y$, the expectation $\E[(Y)_r]$ is the $r$-th \emph{factorial moment} of $Y$.
\end{enumerate}
\end{definition}

For every integer $r\ge 1$, if $\mathcal{K}_0$ is a random subset of a finite set $\mathcal{K}$ and $Y=|\mathcal{K}_0|$, then $(Y)_r$ counts the ordered $r$-tuples of distinct elements of $\mathcal{K}_0$. By linearity of expectation,
\begin{equation}\label{eq:fact_moment}
\E[(Y)_r] = \sum_{\substack{(x_1,\ldots,x_r)\in\mathcal{K}^r \\ \text{pairwise distinct}}} \Prb(x_1,\ldots,x_r\in\mathcal{K}_0).
\end{equation}
Our proof of Theorem~\ref{thm:main} relies on the following classical factorial-moment criterion for Poisson convergence.

\begin{lemma}[{\cite{alon2016,bollobas2001}}]\label{lem:brun}
Let $(Y_n)$ be a sequence of nonnegative integer-valued random variables, and let $\lambda\in(0,\infty)$. If $\E[(Y_n)_r]\to\lambda^r$ as $n\to\infty$ for every fixed integer $r\ge 1$, then $Y_n\xrightarrow{d}\mathrm{Poisson}(\lambda)$.
\end{lemma}

Rather than sampling a $k$-dimensional subspace $\mathcal{C}\subseteq\F_q^n$ directly, we analyze $\mathcal{C}$ via an unconstrained $k\times n$ random matrix $G$ whose entries are chosen independently and uniformly at random from $\F_q$, using the following basic properties.

\begin{lemma}\label{lem:rand_mat}
Let $1\le k<n$, and let $G$ be a random $k\times n$ matrix whose entries are chosen independently and uniformly at random from $\F_q$.
\begin{enumerate}
\item[(a)] For any $h$-dimensional subspace $\mathcal{D}\subseteq\F_q^n$ ($0\le h\le n$),
\begin{equation}\label{eq:subspace_ker}
\Prb(\mathcal{D}\subseteq\ker(G)) = q^{-kh}.
\end{equation}
\item[(b)] For integers $1\le t\le m$, the probability that $t$ vectors chosen independently and uniformly at random from $\F_q^m$ are linearly independent is $\prod_{i=0}^{t-1}(1-q^{i-m})$, and the probability that they are linearly dependent is at most $\sum_{i=0}^{t-1}q^{i-m}$.
\item[(c)] The rank of $G$ satisfies
\begin{equation}\label{eq:rank_def}
\Prb(\rank(G)<k) = 1-\prod_{i=0}^{k-1}(1-q^{i-n}) \le \sum_{i=0}^{k-1}q^{i-n} \le 2q^{k-1-n}.
\end{equation}
When $G$ is conditioned to have full row rank ($\rank(G)=k$), its row space is uniformly distributed over all $[n,k]$ linear codes over $\F_q$ and $\ker(G)$ is its dual code.
\end{enumerate}
\end{lemma}
\begin{proof}
(a) For $h=0$, $\mathcal{D}=\{0\}\subseteq\ker(G)$ holds with probability $1=q^0$. For $1\le h\le n$, extend a basis $u_1,\ldots,u_h$ of $\mathcal{D}$ to a basis $u_1,\ldots,u_n$ of $\F_q^n$ and form the invertible $n\times n$ matrix $P=[u_1^\top\cdots u_n^\top]$. Because right multiplication by $P$ is a bijection on $\F_q^{k\times n}$, the matrix $GP=[Gu_1^\top\cdots Gu_n^\top]$ is uniform on $\F_q^{k\times n}$. In particular, its first $h$ columns $Gu_1^\top,\ldots,Gu_h^\top$ consist of $kh$ independent entries uniformly distributed in $\F_q$, and hence $\Prb(\mathcal{D}\subseteq\ker(G))=\Prb(Gu_1^\top=\cdots=Gu_h^\top=0)=q^{-kh}$.

(b) Let $x_1,\ldots,x_t\in\F_q^m$ be chosen independently and uniformly at random, and let $W_i$ be the event that $x_1,\ldots,x_i$ are linearly independent ($0\le i\le t$, with $\Prb(W_0)=1$). Given $W_i$, the span of $x_1,\ldots,x_i$ has size $q^i$, so $\Prb(W_{i+1}\mid W_i)=1-q^{i-m}$ for $0\le i\le t-1$. Hence
\[
\Prb(W_t)=\prod_{i=0}^{t-1}\Prb(W_{i+1}\mid W_i)=\prod_{i=0}^{t-1}(1-q^{i-m}),
\]
\[
\Prb(W_t^c)=\sum_{i=0}^{t-1}\Prb(W_i\cap W_{i+1}^c)\le\sum_{i=0}^{t-1}q^{i-m}.
\]

(c) Applying~(b) with $m=n$ and $t=k$ to the $k$ rows of $G$ and using $\sum_{i=0}^{k-1}q^{i-n}\le q^{k-1-n}/(1-q^{-1})\le 2q^{k-1-n}$ establishes~\eqref{eq:rank_def}. Every $k$-dimensional subspace of $\F_q^n$ has $\prod_{i=0}^{k-1}(q^k-q^i)$ ordered bases, each forming a rank-$k$ generator matrix. Thus, given $\rank(G)=k$, the row space of $G$ is uniform over all $[n,k]$ linear codes, with dual code $\ker(G)$.
\end{proof}

For later reference, we record four elementary probability bounds.

\begin{lemma}\label{lem:prob_comp}
Fix a probability space on which all events and random variables below are defined.
\begin{enumerate}
\item[(a)] \emph{(Union bound)} For any events $E_1,\ldots,E_m$ ($m\ge 1$), $\Prb\bigl(\bigcup_{i=1}^m E_i\bigr)\le\sum_{i=1}^m\Prb(E_i)$.
\item[(b)] \emph{(Markov's inequality)} For any nonnegative random variable $Y$ with finite expectation and any real number $a>0$, $\Prb(Y\ge a)\le\E[Y]/a$.
\item[(c)] For any nonnegative integer-valued random variables $X_1,X_2$ and every integer $j\ge 0$,
\[
|\Prb(X_1=j)-\Prb(X_2=j)|\le\Prb(X_1\ne X_2).
\]
\item[(d)] For any events $E,F$ with $\Prb(E)>0$,
\[
|\Prb(F)-\Prb(F\mid E)|\le\Prb(E^c).
\]
\end{enumerate}
\end{lemma}
\begin{proof}
Parts~(a) and~(b) are standard. For~(c), since $\{X_1=j\}\subseteq\{X_2=j\}\cup\{X_1\ne X_2\}$, monotonicity and~(a) give $\Prb(X_1=j)-\Prb(X_2=j)\le\Prb(X_1\ne X_2)$; swapping $X_1$ and $X_2$ yields the claim. For~(d), since $\Prb(F)=\Prb(E)\Prb(F\mid E)+\Prb(F\cap E^c)$ and $\Prb(E)=1-\Prb(E^c)$, we obtain
\[
\Prb(F)-\Prb(F\mid E)=\Prb(F\cap E^c)-\Prb(E^c)\Prb(F\mid E).
\]
Since $F\cap E^c\subseteq E^c$ and $0\le\Prb(F\mid E)\le 1$, both terms on the right-hand side lie in $[0,\Prb(E^c)]$, so their difference has absolute value at most $\Prb(E^c)$.
\end{proof}

\section{Main Results and Proof Overview}\label{sec:main_overview}
In this section, we state our main results and outline the proof of Theorem~\ref{thm:main}.

\subsection{Main Results}\label{sec:main_results}
For an $[n,k]$ linear code $\mathcal{C}\subseteq\F_q^n$ with $1\le k<n$, define its family of non-information sets and their count by
\[
\mathcal{B}(\mathcal{C})=\left\{S\in\binom{[n]}{k}:S\text{ is not an information set of }\mathcal{C}\right\}, \qquad Z(\mathcal{C})=|\mathcal{B}(\mathcal{C})|.
\]
By Lemma~\ref{lem:mds_dual}(a), $\mathcal{C}$ is MDS if and only if $Z(\mathcal{C})=0$.

\begin{theorem}\label{thm:main}
Let $(n,k,q)$ be a sequence of parameters with $n\to\infty$, $1\le k<n$, and $q$ a prime power. Let $\mathcal{C}$ be an $[n,k]$ linear code chosen uniformly at random from all $k$-dimensional subspaces of $\F_q^n$. Suppose that
\begin{equation}\label{eq:regime}
\frac{\binom{n}{k}}{q}\longrightarrow\lambda\in(0,\infty).
\end{equation}
Then for every fixed integer $j\ge 0$,
\begin{equation}\label{eq:poisson_limit}
\Prb(Z(\mathcal{C})=j)\longrightarrow e^{-\lambda}\frac{\lambda^j}{j!},
\end{equation}
that is, $Z(\mathcal{C})\xrightarrow{d}\mathrm{Poisson}(\lambda)$. In particular, taking $j=0$ gives $\Prb(\mathcal{C}\text{ is MDS})\to e^{-\lambda}$.
\end{theorem}

Passing to systematic generator matrices $[I_k\mid A]$ yields the corresponding Poisson limit for random matrices.

\begin{corollary}\label{cor:matrix}
Let $(n,k,q)$ be a sequence of parameters with $n\to\infty$, $1\le k<n$, and $q$ a prime power. Let $A$ be a uniformly random $k\times(n-k)$ matrix over $\F_q$. If $\binom{n}{k}/q\to\lambda\in(0,\infty)$, then the number of singular square submatrices of $A$ converges in distribution to $\mathrm{Poisson}(\lambda)$. In particular, $\Prb(A\text{ is super-regular})\to e^{-\lambda}$.
\end{corollary}

\begin{remark}\label{rem:square}
For a uniformly random $k\times k$ matrix $A$ over $\F_q$ with $k\to\infty$, Appuswamy et al.~\cite{appuswamy2026} proved that $\Prb(A\text{ is super-regular})$ tends to $1$ if $4^k/(q\sqrt{k})\to 0$ and to $0$ if $4^k/(q\sqrt{k})\to\infty$, and conjectured that $\Prb(A\text{ is super-regular})\to e^{-\lambda}$ whenever $\binom{2k}{k}/q\to\lambda\in(0,\infty)$. Taking $n=2k$ in Corollary~\ref{cor:matrix} settles this conjecture, and Stirling's formula $\binom{2k}{k}\sim 4^k/\sqrt{\pi k}$ shows that $4^k/(q\sqrt{k})\to\gamma\in(0,\infty)$ corresponds to $\lambda=\gamma/\sqrt{\pi}$, yielding $\Prb(A\text{ is super-regular})\to e^{-\gamma/\sqrt{\pi}}$.
\end{remark}

\subsection{Proof Overview}\label{sec:overview}
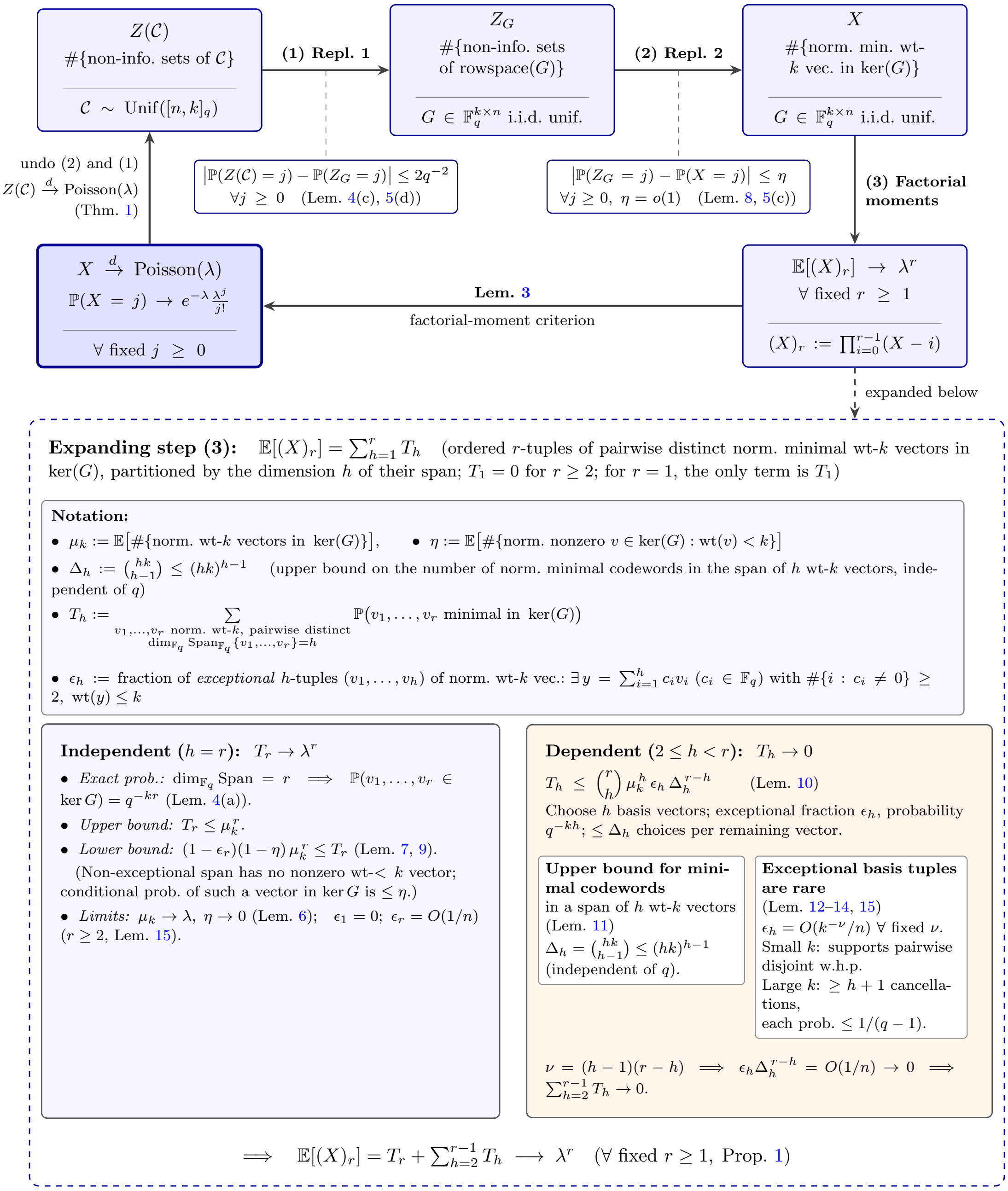
\begin{figure}[H]
\centering
\resizebox{0.88\textwidth}{!}{%
\begin{tikzpicture}[
  font=\footnotesize,
  >={Stealth[length=2.2mm,width=1.8mm]},
  main/.style={draw=blue!55!black, fill=blue!6, rounded corners=3pt,
    line width=0.7pt, align=center, text width=3.85cm, minimum height=2.25cm,
    inner sep=4pt},
  goal/.style={main, line width=1.4pt, fill=blue!12},
  arr/.style={->, line width=0.9pt, draw=black!75},
  lab/.style={font=\scriptsize, inner sep=1pt, align=center},
  bridge/.style={draw=blue!45!black, fill=white, rounded corners=2.5pt,
    line width=0.6pt, font=\scriptsize, align=center, inner sep=3.5pt},
  symbar/.style={draw=black!50, fill=blue!3, rounded corners=2.5pt,
    line width=0.55pt, font=\scriptsize, align=left, inner sep=5pt},
  casebox/.style={draw=black!65, rounded corners=3pt, line width=0.7pt,
    inner sep=6pt},
  subc/.style={draw=black!45, fill=white, rounded corners=2pt, line width=0.5pt,
    align=left, inner sep=3.5pt, font=\scriptsize},
]

\node[main] (Z)  at (0,0)
  {\textbf{\small $Z(\C)$}\\[3pt]
   \#\{non-info.\ sets of $\C$\}\\[2pt]
   \color{black!55}\rule{3.2cm}{0.3pt}\color{black}\\[2pt]
   $\C \sim \mathrm{Unif}([n,k]_q)$};

\node[main] (ZG) at (6.5,0)
  {\textbf{\small $Z_G$}\\[3pt]
   \#\{non-info.\ sets of $\rowspace(G)$\}\\[2pt]
   \color{black!55}\rule{3.2cm}{0.3pt}\color{black}\\[2pt]
   $G\in\F_q^{k\times n}$ i.i.d.\ unif.};

\node[main] (X)  at (13.0,0)
  {\textbf{\small $X$}\\[3pt]
   \#\{norm.\ min.\ wt-$k$ vec.\ in $\ker(G)$\}\\[2pt]
   \color{black!55}\rule{3.2cm}{0.3pt}\color{black}\\[2pt]
   $G\in\F_q^{k\times n}$ i.i.d.\ unif.};

\node[goal] (P)  at (0,-4.35)
  {\textbf{\small $X\xrightarrow{d}\Pois(\lambda)$}\\[3pt]
   $\Prb(X=j)\to e^{-\lambda}\frac{\lambda^j}{j!}$\\[2pt]
   \color{black!55}\rule{3.2cm}{0.3pt}\color{black}\\[2pt]
   $\forall\text{ fixed }j\ge 0$};

\node[main] (M)  at (13.0,-4.35)
  {\textbf{\small $\E[(X)_r]\to\lambda^r$}\\[3pt]
   $\forall\text{ fixed }r\ge 1$\\[2pt]
   \color{black!55}\rule{3.2cm}{0.3pt}\color{black}\\[2pt]
   $(X)_r := \prod_{i=0}^{r-1}(X-i)$};

\draw[arr] (Z.east) -- (ZG.west)
  node[midway, above=3pt, lab] {\textbf{(1) Repl.\ 1}};
\draw[arr] (ZG.east) -- (X.west)
  node[midway, above=3pt, lab] {\textbf{(2) Repl.\ 2}};
\draw[arr] (X.south) -- (M.north)
  node[midway, right=4pt, lab, align=left] {\textbf{(3) Factorial}\\\textbf{moments}};
\draw[arr] (M.west) -- (P.east)
  node[midway, above=3pt, lab] {\textbf{Lem.~\ref{lem:brun}}}
  node[midway, below=3pt, lab] {factorial-moment criterion};
\draw[arr, line width=1.1pt] (P.north) -- (Z.south)
  node[midway, left=4pt, lab, align=right] {undo (2) and (1)\\[1pt]$Z(\C)\xrightarrow{d}\Pois(\lambda)$\\[1pt](Thm.~\ref{thm:main})};

\coordinate (m1) at ($(Z.east)!0.5!(ZG.west)$);
\coordinate (m2) at ($(ZG.east)!0.5!(X.west)$);

\node[bridge, anchor=north, text width=4.6cm] (b1) at ($(m1)+(0,-1.65)$)
  {$\bigl|\Prb(Z(\C)=j)-\Prb(Z_G=j)\bigr| \le 2q^{-2}$\\[2pt]
   $\forall j\ge 0$\quad (Lem.~\ref{lem:rand_mat}(c), \ref{lem:prob_comp}(d))};

\node[bridge, anchor=north, text width=4.6cm] (b2) at ($(m2)+(0,-1.65)$)
  {$\bigl|\Prb(Z_G=j)-\Prb(X=j)\bigr| \le \eta$\\[2pt]
   $\forall j\ge 0,\;\eta=o(1)$\quad (Lem.~\ref{lem:z_eq_x}, \ref{lem:prob_comp}(c))};

\draw[dashed, black!55] (m1) -- (b1.north);
\draw[dashed, black!55] (m2) -- (b2.north);

\node[anchor=north west, text width=17.0cm, font=\small] (pt) at (-2.0,-6.65)
  {\textbf{Expanding step (3):\quad
   $\E[(X)_r] = \sum_{h=1}^{r} T_h$}\quad
   {\footnotesize(ordered $r$-tuples of pairwise distinct norm.\ minimal wt-$k$ vectors in $\ker(G)$, partitioned by the dimension $h$ of their span; $T_1=0$ for $r\ge 2$; for $r=1$, the only term is $T_1$)}};

\node[symbar, anchor=north west, text width=16.65cm] (syms) at ($(pt.south west)+(0,-0.22)$)
  {\textbf{Notation:}\\[3pt]
   $\bullet$\; $\mu_k := \E\bigl[\#\{\text{norm.\ wt-}k\text{ vectors in }\ker(G)\}\bigr]$,\qquad
   $\bullet$\; $\eta := \E\bigl[\#\{\text{norm.\ nonzero }v\in\ker(G):\wt(v)<k\}\bigr]$\\[3pt]
   $\bullet$\; $\Delta_h := \binom{hk}{h-1}\le (hk)^{h-1}$ \quad (upper bound on the number of norm.\ minimal codewords in the span of $h$ wt-$k$ vectors, independent of $q$)\\[3pt]
   $\bullet$\; $T_h := \sum\limits_{\substack{v_1,\dots,v_r\text{ norm.\ wt-}k,\ \text{pairwise distinct}\\ \dim_{\F_q}\Span_{\F_q}\{v_1,\dots,v_r\}=h}}
     \Prb\bigl(v_1,\dots,v_r\text{ minimal in }\ker(G)\bigr)$\\[6pt]
   $\bullet$\; $\epsilon_h := \text{fraction of \emph{exceptional} $h$-tuples } (v_1,\dots,v_h)\text{ of norm.\ wt-}k\text{ vec.:}\ \exists\, y=\sum_{i=1}^h c_i v_i\ (c_i\in\F_q)\text{ with }\#\{i:c_i\neq 0\}\ge 2,\ \wt(y)\le k$};

\node[anchor=north west, text width=7.75cm, align=left, font=\scriptsize] (I) at ($(syms.south west)+(0.22,-0.38)$)
  {\textbf{\footnotesize Independent ($h=r$):\; $T_r \to \lambda^r$}\\[4pt]
   $\bullet$\; \emph{Exact prob.:} $\dim_{\F_q}\Span=r \implies \Prb(v_1,\dots,v_r\in\ker G)=q^{-kr}$ (Lem.~\ref{lem:rand_mat}(a)).\\[3pt]
   $\bullet$\; \emph{Upper bound:} $T_r \le \mu_k^{\,r}$.\\[3pt]
   $\bullet$\; \emph{Lower bound:} $(1-\epsilon_r)(1-\eta)\,\mu_k^{\,r} \le T_r$ (Lem.~\ref{lem:cond_short}, \ref{lem:T_indep}).\\[2pt]
   \hspace*{0.9em}(Non-exceptional span has no nonzero wt-$<k$ vector; conditional prob.\ of such a vector in $\ker G$ is $\le \eta$.)\\[3pt]
   $\bullet$\; \emph{Limits:} $\mu_k\to\lambda,\;\eta\to 0$ (Lem.~\ref{lem:mu_eta});\quad $\epsilon_1=0;\ \epsilon_r = O(1/n)$ ($r\ge 2$, Lem.~\ref{lem:eps_unified}).};

\node[anchor=north west, text width=7.89cm, align=left, font=\scriptsize] (Dh) at ($(I.north east)+(0.92,0)$)
  {\textbf{\footnotesize Dependent ($2\le h<r$):\; $T_h \to 0$}\\[4pt]
   $\displaystyle T_h \;\le\; \binom{r}{h}\,\mu_k^{\,h}\,\epsilon_h\,\Delta_h^{\,r-h}$
   \qquad (Lem.~\ref{lem:T_dep})\\[2pt]
   Choose $h$ basis vectors; exceptional fraction $\epsilon_h$, probability $q^{-kh}$; $\le \Delta_h$ choices per remaining vector.};

\node[subc, anchor=north west, text width=3.55cm] (DA) at ($(Dh.south west)+(0,-0.2)$)
  {\textbf{Upper bound for minimal codewords}\\
   in a span of $h$ wt-$k$ vectors\\
   (Lem.~\ref{lem:subspace_min})\\[1pt]
   $\Delta_h = \binom{hk}{h-1} \le (hk)^{h-1}$\\
   (independent of $q$).};

\node[subc, anchor=north west, text width=3.66cm] (DB) at ($(DA.north east)+(0.18,0)$)
  {\textbf{Exceptional basis tuples are rare}\\
   (Lem.~\ref{lem:eps_small}--\ref{lem:eps_large}, \ref{lem:eps_unified})\\[1pt]
   $\epsilon_h = O(k^{-\nu}/n)$ $\forall$ fixed $\nu$.\\
   Small $k$: supports pairwise disjoint w.h.p.\\
   Large $k$: $\ge h+1$ cancellations,\\
   each prob.\ $\le 1/(q-1)$.};

\node[anchor=north west, text width=7.89cm, align=left, font=\scriptsize] (Df)
  at ($(DA.south west |- DB.south)+(0,-0.2)$)
  {$\nu=(h-1)(r-h) \implies \epsilon_h\Delta_h^{\,r-h} = O(1/n)\to 0 \implies \sum_{h=2}^{r-1} T_h \to 0$.};

\begin{scope}[on background layer]
  \node[casebox, fill=orange!8, fit=(Dh)(DA)(DB)(Df)] (Dbox) {};
  \coordinate (dt) at ($(I.north |- Dbox.north)+(0,-6pt)$);
  \coordinate (db) at ($(I.south |- Dbox.south)+(0,6pt)$);
  \node[casebox, fill=green!7!blue!4, fit=(I)(dt)(db)] (Ibox) {};
\end{scope}

\node[anchor=north, font=\small] (concl) at ($(Ibox.south west)!0.5!(Dbox.south east)+(0,-0.32)$)
  {$\Longrightarrow\quad \E[(X)_r] = T_r + \sum_{h=2}^{r-1} T_h \;\longrightarrow\; \lambda^r
   \quad (\forall\text{ fixed }r\ge 1,\;\text{Prop.~\ref{prop:fact_conv}})$};

\begin{scope}[on background layer]
  \node[draw=blue!55!black, dashed, rounded corners=5pt, line width=0.7pt,
        fit=(pt)(syms)(Ibox)(Dbox)(concl), inner sep=6pt] (panel) {};
\end{scope}

\draw[arr, dashed] (M.south) -- (M.south |- panel.north);
\node[lab, anchor=west] at ($(M.south |- panel.north)!0.5!(M.south)+(0.15,0)$) {expanded below};

\end{tikzpicture}}
\caption{Overview of the proof of Theorem~\ref{thm:main} (w.l.o.g.\ $1\le k\le n/2$ by Lemma~\ref{lem:mds_dual}(b); throughout, $\binom nk/q\to\lambda\in(0,\infty)$ and $q\to\infty$; see Remark~\ref{rem:blowup} for why $Z(\C)$ is not handled directly). \emph{Top:} the counted object undergoes two replacements ((1) and (2)), each shifting $\Prb(\text{count}=j)$ by at most the explicit bound beneath its arrow, followed by moment convergence (3) and the factorial-moment criterion (Lemma~\ref{lem:brun}), closing the loop back to $Z(\C)$. \emph{Bottom:} exact expansion of step (3) with all quantities defined in the notation bar.}
\label{fig:overview}
\end{figure}

By duality, we may assume $1\le k\le n/2$ throughout the proof of Theorem~\ref{thm:main}. We aim to apply the factorial-moment criterion (Lemma~\ref{lem:brun}), which cannot always be applied directly to $Z(\mathcal{C})$ (see Remark~\ref{rem:blowup}). The proof therefore proceeds in four steps (summarized in Figure~\ref{fig:overview}):
\begin{enumerate}
\item \textbf{Replace $\mathcal{C}$ by $\rowspace(G)$ (Step~(1)).} Let $G\in\F_q^{k\times n}$ have i.i.d. uniform entries. Conditional on $\rank(G)=k$, $\rowspace(G)$ is uniform over all $[n,k]$ codes, so $\Prb(Z(\mathcal{C})=j)=\Prb(Z_G=j\mid \rank(G)=k)$. Since $\Prb(\rank(G)<k)\le 2q^{-2}$, conditioning changes this probability by at most $2q^{-2}$ (Lemmas~\ref{lem:rand_mat}(c) and~\ref{lem:prob_comp}(d)).
\item \textbf{Replace $Z_G$ by $X$ (Step~(2)).} Let $X$ count normalized minimal weight-$k$ codewords in $\ker(G)$ instead of non-information sets $Z_G$ of $\rowspace(G)$. Lemma~\ref{lem:z_eq_x} gives $\Prb(Z_G\ne X)=o(1)$. 
\item \textbf{Compute the factorial moments by span dimension (Step~(3)).}
For every fixed integer $r\ge 1$, our goal is to show that $\E[(X)_r]\longrightarrow\lambda^r$.
Define
\[
\Omega_k := \{v\in\F_q^n : v\text{ normalized},\ \wt(v)=k\},
\qquad
N_k := |\Omega_k| = \binom{n}{k}(q-1)^{k-1},
\]
and
\[
\mathcal{X}(G) := \{v\in\Omega_k : v\text{ minimal in }\ker(G)\},
\qquad
X := |\mathcal{X}(G)|.
\]
Then $(X)_r$ counts ordered $r$-tuples of distinct vectors in $\mathcal{X}(G)$, and taking expectations gives
\begin{align*}
(X)_r
&= \sum_{\substack{(v_1,\ldots,v_r)\in\Omega_k^r\\\text{pairwise distinct}}}
   \mathbf{1}\{v_1,\ldots,v_r\in\mathcal{X}(G)\}, \\
\E[(X)_r]
&= \sum_{\substack{(v_1,\ldots,v_r)\in\Omega_k^r\\\text{pairwise distinct}}}
   \Prb\bigl(v_1,\ldots,v_r\in\mathcal{X}(G)\bigr).
\end{align*}
To control the dependence among $v_1,\ldots,v_r$, let $\mathcal{D}_v := \Span_{\F_q}\{v_1,\ldots,v_r\}$ and partition the sum by $h = \dim_{\F_q}(\mathcal{D}_v)$:
\[
\E[(X)_r] = \sum_{h=1}^{r} T_h,
\qquad
T_h := \sum_{\substack{(v_1,\ldots,v_r)\in\Omega_k^r\text{ pairwise distinct}\\\dim_{\F_q}(\mathcal{D}_v)=h}}
\Prb\bigl(v_1,\ldots,v_r\in\mathcal{X}(G)\bigr).
\]
Let $\mu_k := \E[|\Omega_k\cap\ker(G)|] = N_k q^{-k}$ and $\eta := \E[Q_{<k}]$, where $Q_{<k} := \sum_{s=1}^{k-1}|\Omega_s\cap\ker(G)|$. Here an $h$-tuple is called exceptional if a linear combination involving at least two of its vectors has weight at most $k$, and $\epsilon_h$ denotes the fraction of exceptional $h$-tuples in $\Omega_k^h$. We analyze the \emph{independent term} $T_r$ and the \emph{dependent terms} $T_h$ ($2\le h\le r-1$) separately:
\begin{itemize}
\item \emph{Independent term $T_r$.} We will prove that
\[
(1-\epsilon_r)(1-\eta)\mu_k^r \;\le\; T_r \;\le\; \mu_k^r
\qquad(\text{Lem.~\ref{lem:T_indep}}).
\]
The upper bound follows from $\Prb(\mathcal{D}_v\subseteq\ker(G))=q^{-kr}$, and the lower bound restricts to \emph{non-exceptional} tuples and uses $\Prb(Q_{<k}\ge 1\mid\mathcal{D}_v\subseteq\ker(G))\le\eta$ (Lem.~\ref{lem:cond_short}).

\item \emph{Dependent terms $T_h$ ($2\le h\le r-1$).} Define $\Delta_h := \binom{hk}{h-1}$ and the \emph{exceptional $h$-tuples}
\[
\begin{gathered}
\mathcal{E}_h := \left\{(u_1,\ldots,u_h)\in\Omega_k^h :
  \exists\,a=(a_1,\ldots,a_h)\in\F_q^h,\ \wt(a)\ge 2,\ \wt\!\Bigl(\sum_{i=1}^h a_i u_i\Bigr)\le k\right\}, \\
\epsilon_h := \frac{|\mathcal{E}_h|}{N_k^h}.
\end{gathered}
\]
We will prove that
\[
T_h \;\le\; \binom{r}{h}\,\mu_k^h\,\epsilon_h\,\Delta_h^{r-h}
\qquad(\text{Lem.~\ref{lem:T_dep}}).
\]
Here the selected $h$ basis vectors of $\mathcal{D}_v$ must lie in $\mathcal{E}_h$, $\Prb(\mathcal{D}_v\subseteq\ker(G))=q^{-kh}$, and each remaining vector has at most $\Delta_h$ choices independent of $q$ (Lem.~\ref{lem:subspace_min}).
\end{itemize}

Combining the bounds above gives
\[
(1-\epsilon_r)(1-\eta)\mu_k^r
\;\le\; \E[(X)_r] = T_r + \sum_{h=2}^{r-1} T_h
\;\le\; \mu_k^r + \sum_{h=2}^{r-1} \binom{r}{h}\mu_k^h\epsilon_h\Delta_h^{r-h}
\]
(with the sum empty for $r=1,2$). Since $\mu_k\to\lambda$ and $\eta=o(1)$ (Lem.~\ref{lem:mu_eta}), while $k^\nu\epsilon_h = O_{h,\nu,\lambda}(1/n)$ for all fixed $h\ge 2$ and $\nu\ge 0$ (Lem.~\ref{lem:eps_unified}), we have $\epsilon_1=0$ and $\epsilon_r=o(1)$ for $r\ge 2$. For $2\le h\le r-1$, taking $\nu=(h-1)(r-h)$ to absorb $\Delta_h^{r-h}\le(hk)^{(h-1)(r-h)}$ gives $\epsilon_h\Delta_h^{r-h}=O_{h,r,\lambda}(1/n)\to 0$. Both sides therefore tend to $\lambda^r$, proving $\E[(X)_r]\to\lambda^r$ (Prop.~\ref{prop:fact_conv}).
\item \textbf{Transfer back and deduce Corollary~\ref{cor:matrix}.} Apply Lemma~\ref{lem:brun} to obtain $X\xrightarrow{d}\mathrm{Poisson}(\lambda)$, undo Steps~(2) and~(1) to prove Theorem~\ref{thm:main}, and condition on $[k]$ being an information set to obtain Corollary~\ref{cor:matrix}.
\end{enumerate}

\begin{remark}[Why we replace $Z_G$ by $X$]\label{rem:blowup}
The factorial-moment criterion requires finite limits for all fixed factorial moments, but it cannot be applied directly to $Z(\mathcal C)$ because one rare degeneracy may create many non-information sets at once. For a concrete example, take $k=2$ and $q\sim\binom n2/\lambda\sim n^2/(2\lambda)$. Let $G$ be the unconstrained random $2\times n$ matrix, and let $E_i$ be the event that its $i$th column is zero. Conditional on $\rank(G)=2$, inclusion--exclusion gives
\[
\Prb\!\left(\bigcup_{i=1}^n E_i\mid\rank(G)=2\right)=(1+o(1))nq^{-2}=(4\lambda^2+o(1))n^{-3}.
\]
On $E_i$, every $2$-set containing $i$ is a non-information set, so $Z(\rowspace G)\ge n-1$. Since $\rowspace(G)$ conditional on $\rank(G)=2$ is a uniform random $[n,2]$ code,
\[
\E[(Z(\mathcal C))_4]\ge (4\lambda^2+o(1))n^{-3}(n-1)_4=(4\lambda^2+o(1))n\longrightarrow\infty.
\]
Thus the factorial moments of $Z(\mathcal C)$ do not have the finite limits required by the Poisson criterion. We therefore use $X$, the number of normalized minimal weight-$k$ codewords in $\ker(G)$. The zero-column event puts the corresponding unit vector in $\ker(G)$, so weight-$k$ kernel vectors containing that coordinate are nonminimal and do not create the same simultaneous contribution to $X$. The subsequent analysis shows that $X$ has the required factorial-moment limits and can be transferred back to $Z(\mathcal C)$.
\end{remark}

\section{Proofs of the Main Results}\label{sec:proofs}
We prove Theorem~\ref{thm:main} and Corollary~\ref{cor:matrix} following the four steps summarized in Figure~\ref{fig:overview}. We first use duality to reduce the proof to the range $k\le n/2$, then make the two replacements described in the overview, establish the factorial-moment limit, and finally transfer the result back to random codes and systematic matrices. By Lemma~\ref{lem:mds_dual}(b), $S\in\mathcal{B}(\mathcal{C})$ if and only if $[n]\setminus S\in\mathcal{B}(\mathcal{C}^\perp)$, so $Z(\mathcal{C})=Z(\mathcal{C}^\perp)$. Since $\mathcal{C}\mapsto\mathcal{C}^\perp$ is a bijection between $k$-dimensional and $(n-k)$-dimensional subspaces of $\F_q^n$ and $\binom{n}{n-k}=\binom{n}{k}$, replacing $\mathcal{C}$ by $\mathcal{C}^\perp$ and $k$ by $n-k$ whenever $k>n/2$ preserves both the distribution of $Z(\mathcal{C})$ and~\eqref{eq:regime}.

\medskip
\noindent\textbf{Standing assumption.} For the remainder of the proof of Theorem~\ref{thm:main}, we work under
\[
 n\to\infty, \qquad 1\le k\le n/2, \qquad \binom{n}{k}/q\to\lambda\in(0,\infty).
\]
Since $\binom{n}{k}\ge n$, this also implies $q\to\infty$.

\subsection{From Non-information Sets to Minimal Codewords in the Kernel}\label{sec:reduction}
We now carry out the replacement $Z_G\rightsquigarrow X$ from Step~(2) of the overview. Let $G$ be a random $k\times n$ matrix whose entries are chosen independently and uniformly at random from $\F_q$, and define
\[
\mathcal{B}_G = \left\{S\in\binom{[n]}{k}:\rank(G_S)<k\right\}, \qquad Z_G = |\mathcal{B}_G|.
\]
For $1\le s\le n$, let $\Omega_s$ be the set of normalized weight-$s$ vectors in $\F_q^n$, which has size $|\Omega_s|=\binom{n}{s}(q-1)^{s-1}$, and put $N_k=|\Omega_k|=\binom{n}{k}(q-1)^{k-1}$. By~\eqref{eq:subspace_ker}, each $v\in\Omega_s$ lies in $\ker(G)$ with probability $q^{-k}$. Thus
\begin{equation}\label{eq:mu_s}
\mu_s := \E[|\Omega_s\cap\ker(G)|] = q^{-k}\binom{n}{s}(q-1)^{s-1},
\end{equation}
and in particular $\mu_k=N_k q^{-k}$. Let $Q_{<k}=\sum_{s=1}^{k-1}|\Omega_s\cap\ker(G)|$ be the number of normalized codewords of weight less than $k$ in $\ker(G)$, with expectation
\begin{equation}\label{eq:eta}
\eta := \E[Q_{<k}] = \sum_{s=1}^{k-1}\mu_s.
\end{equation}
Let $\mathcal{M}$ be the family of supports of all minimal codewords of weight $k$ in $\ker(G)$, and set $X=|\mathcal{M}|$. By Lemma~\ref{lem:min_char}, $X$ is also the number of normalized minimal codewords of weight $k$ in $\ker(G)$. Moreover, $\mathcal{M}\subseteq\mathcal{B}_G$, because every $S\in\mathcal{M}$ supports a nonzero vector in $\ker(G)\cap V_S$ and thus forces $\rank(G_S)<k$.

\begin{lemma}\label{lem:mu_eta}
The expected counts $\mu_k$ and $\eta$ in~\eqref{eq:mu_s}--\eqref{eq:eta} satisfy:
\begin{enumerate}
\item[(a)] $\mu_k = \frac{\binom{n}{k}}{q}\bigl(1-\frac{1}{q}\bigr)^{k-1}\longrightarrow\lambda$.
\item[(b)] If $q\ge 3$, then $\eta\le\frac{\mu_k}{q-2}$, and hence $\eta=o(1)$.
\end{enumerate}
\end{lemma}
\begin{proof}
(a) If $k=1$, then $(1-1/q)^{k-1}=1$. If $2\le k\le n/2$, then by~\eqref{eq:regime} we have $q\ge\binom{n}{k}/(2\lambda)\ge\binom{n}{2}/(2\lambda)$ for all sufficiently large $n$. Thus $(k-1)/q\le n/q=O_\lambda(1/n)\to 0$. By Bernoulli's inequality,
\[
1-\frac{k-1}{q}\le\left(1-\frac{1}{q}\right)^{k-1}\le 1,
\]
and thus $\mu_k\to\lambda$.

(b) For $2\le s\le k\le n/2$, we have $s<n-s+1$, and~\eqref{eq:mu_s} gives
\[
\frac{\mu_{s-1}}{\mu_s} = \frac{s}{(n-s+1)(q-1)} \le \frac{1}{q-1}.
\]
For $q\ge 3$, \eqref{eq:eta} implies (with empty sums equal to $0$ when $k=1$)
\[
\eta = \sum_{s=1}^{k-1}\mu_s \le \mu_k\sum_{i=1}^{k-1}(q-1)^{-i} \le \frac{\mu_k}{q-2},
\]
and since $\mu_k\to\lambda$ and $q\to\infty$, we have $\eta=o(1)$.
\end{proof}

We next bound the probability that $\ker(G)$ contains a nonzero codeword of weight less than $k$ given a prescribed subspace in $\ker(G)$.

\begin{lemma}\label{lem:cond_short}
Let $\mathcal{D}\subseteq\F_q^n$ be a subspace such that either $\mathcal{D}=\{0\}$ or $d(\mathcal{D})\ge k$. Then
\[
\E[Q_{<k}\mid\mathcal{D}\subseteq\ker(G)] = \eta, \qquad \Prb(Q_{<k}\ge 1\mid\mathcal{D}\subseteq\ker(G)) \le \eta.
\]
\end{lemma}
\begin{proof}
Let $h=\dim_{\F_q}(\mathcal{D})$. Because $\mathcal{D}$ contains no nonzero vector of weight less than $k$, every $z\in\bigcup_{s=1}^{k-1}\Omega_s$ lies outside $\mathcal{D}$, and thus $\dim_{\F_q}(\mathcal{D}+\Span_{\F_q}\{z\})=h+1$. Applying~\eqref{eq:subspace_ker} twice gives
\[
\Prb(z\in\ker(G)\mid\mathcal{D}\subseteq\ker(G)) = \frac{\Prb(\mathcal{D}+\Span_{\F_q}\{z\}\subseteq\ker(G))}{\Prb(\mathcal{D}\subseteq\ker(G))} = \frac{q^{-k(h+1)}}{q^{-kh}} = q^{-k}.
\]
Summing over $z\in\bigcup_{s=1}^{k-1}\Omega_s$ gives $\E[Q_{<k}\mid\mathcal{D}\subseteq\ker(G)]=\sum_{s=1}^{k-1}|\Omega_s|q^{-k}=\eta$. Markov's inequality then yields $\Prb(Q_{<k}\ge 1\mid\mathcal{D}\subseteq\ker(G))\le\eta$.
\end{proof}

The preceding estimate now lets us compare $Z_G$ and $X$. With probability tending to one, every $S\in\mathcal{B}_G$ (a non-information set of $\rowspace(G)$ when $\rank(G)=k$) is the support of a minimal weight-$k$ codeword in $\ker(G)$.

\begin{lemma}\label{lem:z_eq_x}
We have $\{Q_{<k}=0\}\subseteq\{\mathcal{B}_G=\mathcal{M}\}\subseteq\{Z_G=X\}$, and hence
\begin{equation}\label{eq:z_eq_x}
\Prb(Z_G\ne X)\le\Prb(\mathcal{B}_G\ne\mathcal{M})\le\Prb(Q_{<k}\ge 1)\le\eta=o(1).
\end{equation}
\end{lemma}
\begin{proof}
Suppose that $Q_{<k}=0$. Then $\ker(G)$ has no nonzero codeword of weight less than $k$. For any $S\in\mathcal{B}_G$, there exists a nonzero codeword $c\in\ker(G)\cap V_S$. Every such $c$ has $\supp(c)=S$ and is minimal in $\ker(G)$, and hence $S\in\mathcal{M}$. Since $\mathcal{M}\subseteq\mathcal{B}_G$, it follows that $\mathcal{B}_G=\mathcal{M}$ and $Z_G=X$. Applying Lemma~\ref{lem:cond_short} with $\mathcal{D}=\{0\}$ and Lemma~\ref{lem:mu_eta}(b) establishes~\eqref{eq:z_eq_x}.
\end{proof}

\subsection{Decomposing Factorial Moments by Span Dimension}\label{sec:moments}
For each integer $r\ge 1$, Lemma~\ref{lem:min_char} and~\eqref{eq:fact_moment} give
\begin{equation}\label{eq:fact_decomp}
\E[(X)_r] = \sum_{\substack{(v_1,\ldots,v_r)\in\Omega_k^r \\ \text{pairwise distinct}}}\Prb(v_1,\ldots,v_r\text{ are all minimal in }\ker(G)) = \sum_{h=1}^r T_h,
\end{equation}
where $T_h$ restricts the sum to ordered $r$-tuples of distinct vectors in $\Omega_k$ whose span has dimension $h$. For $r=1$, the only term is $T_1=\E[X]$. For $r\ge 2$, $T_1=0$ because a one-dimensional subspace contains a unique normalized vector.

The term $T_r$ is the \emph{independent term} (here $h=r$, so $v_1,\ldots,v_r$ are linearly independent). The terms $T_h$ with $2\le h<r$ are the \emph{dependent terms} (here the $r$ vectors span a space of dimension $h<r$, so they are linearly dependent). We will show that the independent term gives the main contribution and that every dependent term is negligible.

For each fixed integer $h\ge 1$, call an $h$-tuple of normalized weight-$k$ vectors \emph{exceptional} if a linear combination involving at least two of its vectors has weight at most $k$. Define
\begin{equation}\label{eq:exc}
\begin{aligned}
&\resizebox{0.88\textwidth}{!}{$\displaystyle
\mathcal{E}_h := \{(u_1,\ldots,u_h)\in\Omega_k^h:\exists\,a=(a_1,\ldots,a_h)\in\F_q^h,\ \wt(a)\ge2,\ \wt(\sum_{i=1}^h a_i u_i)\le k\}$}\\[-1pt]
&\epsilon_h := \frac{|\mathcal{E}_h|}{N_k^h}.
\end{aligned}
\end{equation}
Equivalently, $\epsilon_h$ is the probability that an independently chosen tuple $(u_1,\ldots,u_h)\in\Omega_k^h$ is exceptional. Note that $\mathcal{E}_1=\varnothing$ and $\epsilon_1=0$. If a tuple is non-exceptional, then no linear combination involving at least two of its vectors has weight at most $k$. Since each $u_i$ itself has weight $k$, this implies
\begin{equation}\label{eq:non_exc}
(u_1,\ldots,u_h)\notin\mathcal{E}_h\quad\Longrightarrow\quad
\dim_{\F_q}\Span_{\F_q}\{u_1,\ldots,u_h\}=h,\qquad d\!\left(\Span_{\F_q}\{u_1,\ldots,u_h\}\right)=k.
\end{equation}
Finally, set
\[
\Delta_h:=\binom{hk}{h-1}.
\]
The quantity $\Delta_h$ bounds the number of normalized minimal codewords in a span generated by $h$ weight-$k$ vectors. These definitions isolate the two ingredients needed for the estimates in Section~\ref{sec:bounds}.

\subsection{Estimating the Independent and Dependent Contributions}\label{sec:bounds}
We now estimate the two types of span contributions in the order in which they enter the factorial-moment sum. The independent term is controlled directly by the exact kernel probability. The dependent terms require the auxiliary bounds on $\Delta_h$ and $\epsilon_h$ developed below.

\subsubsection{The Independent Term}\label{sec:indep_term}
\begin{lemma}\label{lem:T_indep}
For every integer $r\ge 1$,
\[
(1-\epsilon_r)(1-\eta)\mu_k^r \le T_r \le \mu_k^r.
\]
\end{lemma}
\begin{proof}
For the upper bound, there are at most $N_k^r$ tuples $(v_1,\ldots,v_r)\in\Omega_k^r$ that span an $r$-dimensional subspace $\mathcal{D}$. Because $v_1,\ldots,v_r\in\ker(G)$ implies $\mathcal{D}\subseteq\ker(G)$, \eqref{eq:subspace_ker} gives
\[
\Prb(v_1,\ldots,v_r\text{ are all minimal in }\ker(G)) \le \Prb(\mathcal{D}\subseteq\ker(G)) = q^{-kr},
\]
and hence $T_r\le N_k^r q^{-kr}=\mu_k^r$.

For the lower bound, fix $(v_1,\ldots,v_r)\in\Omega_k^r\setminus\mathcal{E}_r$ and put $\mathcal{D}=\Span_{\F_q}\{v_1,\ldots,v_r\}$. By~\eqref{eq:non_exc}, $\dim_{\F_q}(\mathcal{D})=r$ (so $v_1,\ldots,v_r$ are distinct) and $d(\mathcal{D})=k$. Lemma~\ref{lem:cond_short} then gives $\Prb(Q_{<k}=0\mid\mathcal{D}\subseteq\ker(G))\ge 1-\eta$. On the event $\{\mathcal{D}\subseteq\ker(G)\}\cap\{Q_{<k}=0\}$, $\ker(G)$ has no nonzero codeword of weight less than $k$, and all $v_1,\ldots,v_r$ are minimal in $\ker(G)$. Hence, by~\eqref{eq:subspace_ker},
\begin{align*}
\Prb(v_1,\ldots,v_r\text{ are all minimal in }\ker(G))
&\ge \Prb(\mathcal{D}\subseteq\ker(G))\Prb(Q_{<k}=0\mid\mathcal{D}\subseteq\ker(G)) \\
&\ge q^{-kr}(1-\eta).
\end{align*}
Summing over all $(1-\epsilon_r)N_k^r$ tuples in $\Omega_k^r\setminus\mathcal{E}_r$ (by~\eqref{eq:exc}) gives $T_r\ge(1-\epsilon_r)N_k^r q^{-kr}(1-\eta)=(1-\epsilon_r)(1-\eta)\mu_k^r$.
\end{proof}

\subsubsection{The Dependent Terms}\label{sec:dep_terms}
We first reduce bounding $T_h$ to estimating $\Delta_h$ and $\epsilon_h$.

\begin{lemma}\label{lem:T_dep}
For every integer $r\ge 3$ and $2\le h\le r-1$,
\[
T_h\le \binom{r}{h}\mu_k^h\epsilon_h\Delta_h^{r-h}.
\]
\end{lemma}
\begin{proof}
Consider an ordered $r$-tuple $(v_1,\ldots,v_r)\in\Omega_k^r$ of pairwise distinct vectors whose span has dimension $h$ and for which all vectors are minimal codewords in $\ker(G)$. Choose the lexicographically smallest subset
\[
\{i_1<\cdots<i_h\}\subseteq[r]
\]
such that $u_j:=v_{i_j}$, $1\le j\le h$, forms a basis of
\[
\mathcal{D}=\Span_{\F_q}\{v_1,\ldots,v_r\}.
\]
Every remaining vector $v_p$ belongs to $\mathcal{D}\cap\Omega_k$ and is distinct from each $u_j$. Hence its representation
\[
v_p=\sum_{j=1}^h a_j u_j
\]
has at least two nonzero coefficients, since a one-term representation would make $v_p$ a scalar multiple of a normalized basis vector and therefore equal to it. Because $\wt(v_p)=k$, this shows that $(u_1,\ldots,u_h)\in\mathcal{E}_h$.

If all $v_1,\ldots,v_r$ are minimal in $\ker(G)$, then $\mathcal{D}\subseteq\ker(G)$ and every remaining vector $v_p$ is minimal in $\mathcal{D}$. By Lemma~\ref{lem:subspace_min} below, there are at most $\Delta_h$ choices for each remaining vector. For each choice of the $h$ basis positions and each exceptional basis tuple, the probability that $\mathcal{D}\subseteq\ker(G)$ is $q^{-kh}$ by~\eqref{eq:subspace_ker}. Therefore
\begin{align*}
T_h
&\le \binom{r}{h}|\mathcal{E}_h|\Delta_h^{r-h}q^{-kh}\\
&=\binom{r}{h}N_k^h\epsilon_h\Delta_h^{r-h}q^{-kh}\\
&=\binom{r}{h}\mu_k^h\epsilon_h\Delta_h^{r-h}.
\end{align*}
\end{proof}

The dependent-term estimate reduces the problem to two quantities. First, $\Delta_h$ bounds the number of minimal codewords that can occur in one $h$-dimensional span. Second, $\epsilon_h$ measures how often the chosen basis tuple admits a short linear combination. We now establish the required bounds.

\begin{lemma}\label{lem:subspace_min}
Let $\mathcal{D}\subseteq\F_q^n$ be an $h$-dimensional subspace with $h\ge 1$, and put $L=\bigcup_{c\in\mathcal{D}}\supp(c)$. Then $\mathcal{D}$ contains at most $\binom{|L|}{h-1}$ normalized minimal codewords. In particular, if $\mathcal{D}$ is spanned by $h$ vectors of weight $k$, then $\mathcal{D}$ contains at most $\Delta_h:=\binom{hk}{h-1}$ normalized minimal codewords.
\end{lemma}
\begin{proof}
Because $\mathcal{D}\subseteq V_L$ has dimension $h$, we have $|L|\ge h$. For $h=1$, $\mathcal{D}$ contains one normalized vector and $\binom{|L|}{0}=1$. Assume $h\ge 2$, and let $B$ be an $h\times n$ generator matrix of $\mathcal{D}$. For each normalized minimal codeword $c=aB\in\mathcal{D}$ ($a\in\F_q^h\setminus\{0\}$), put $J_c=L\setminus\supp(c)$. Since every vector in $\mathcal{D}$ vanishes outside $L$, \eqref{eq:min_char} gives
\[
\{b\in\F_q^h:bB_{J_c}=0\} = \{b\in\F_q^h:bB\in\mathcal{D}\cap V_{\supp(c)}\} = \Span_{\F_q}\{a\},
\]
and $\rank(B_{J_c})=h-1$. We may then assign to $c$ a subset $J\in\binom{J_c}{h-1}\subseteq\binom{L}{h-1}$ with $\rank(B_J)=h-1$. Then
\[
\Span_{\F_q}\{a\} = \{b\in\F_q^h:bB_{J_c}=0\} \subseteq \{b\in\F_q^h:bB_J=0\}.
\]
Since both subspaces have dimension $1$, equality holds. Thus $J$ uniquely determines $\Span_{\F_q}\{a\}$ and $c$, proving that $\mathcal{D}$ contains at most $\binom{|L|}{h-1}$ normalized minimal codewords. If $\mathcal{D}$ is spanned by $u_1,\ldots,u_h$ of weight $k$, then $L=\bigcup_{i=1}^h\supp(u_i)$ satisfies $h\le|L|\le hk$, and consequently $\binom{|L|}{h-1}\le\binom{hk}{h-1}=\Delta_h$.
\end{proof}

We bound $\epsilon_h$ for $h\ge 2$ in two ways: for small (constant) $k$, we bound the probability that two supports intersect; for larger $k$, we show that pairwise unions of supports are large and bound the probability of coordinate cancellations in linear combinations.

For small $k$, the union bound on intersecting supports gives the following estimate.

\begin{lemma}\label{lem:eps_small}
For every fixed integer $h\ge 2$ and all $1\le k\le n$, the exceptional-tuple fraction $\epsilon_h$ in~\eqref{eq:exc} satisfies
\[
\epsilon_h \le \binom{h}{2}\frac{k^2}{n}.
\]
\end{lemma}
\begin{proof}
Let $u_1,\ldots,u_h\in\Omega_k$ be chosen independently and uniformly at random, with supports $S_i=\supp(u_i)$. Since each subset in $\binom{[n]}{k}$ supports $(q-1)^{k-1}$ vectors in $\Omega_k$, the supports $S_1,\ldots,S_h$ are independent and uniformly distributed in $\binom{[n]}{k}$. If $S_1,\ldots,S_h$ are pairwise disjoint, then every $a\in\F_q^h$ with $\wt(a)\ge 2$ satisfies $\wt(\sum_{i=1}^h a_i u_i)=\wt(a)\cdot k\ge 2k>k$, and hence $(u_1,\ldots,u_h)\notin\mathcal{E}_h$. Thus $\{(u_1,\ldots,u_h)\in\mathcal{E}_h\}\subseteq\bigcup_{1\le i<i'\le h}\{S_i\cap S_{i'}\ne\emptyset\}$. For every $l\in[n]$, we have $\Prb(l\in S_1)=\Prb(l\in S_2)=k/n$. By the union bound and Markov's inequality,
\[
\epsilon_h \le \binom{h}{2}\Prb(|S_1\cap S_2|\ge 1) \le \binom{h}{2}\E[|S_1\cap S_2|] = \binom{h}{2}\sum_{l=1}^n\left(\frac{k}{n}\right)^2 = \binom{h}{2}\frac{k^2}{n}. \qedhere
\]
\end{proof}

For the large-$k$ argument, we next bound the probability that two supports have an unusually small union.

\begin{lemma}\label{lem:small_union}
For every fixed integer $h\ge 2$, if $S_1,\ldots,S_h$ are chosen independently and uniformly at random from $\binom{[n]}{k}$, then
\[
\Prb\!\bigl(\exists\, 1\le i<i'\le h : |S_i\cup S_{i'}|<k+h+1\bigr) = O_h\!\left(\frac{n^{2h}}{\binom{n}{k}}\right).
\]
\end{lemma}
\begin{proof}
By the union bound, it suffices to estimate the probability for one fixed pair, say $(S_1,S_2)$. Since $|S_1|=|S_2|=k$,
\[
|S_1\cup S_2|=k+|S_2\setminus S_1|.
\]
Conditional on $S_1$, the random variable $i:=|S_2\setminus S_1|$ has the hypergeometric distribution
\[
\Prb(i=t)=\frac{\binom{k}{t}\binom{n-k}{t}}{\binom{n}{k}},
\qquad 0\le t\le k.
\]
Consequently,
\[
\Prb\bigl(|S_1\cup S_2|<k+h+1\bigr)
=\frac{1}{\binom{n}{k}}\sum_{t=0}^{h}\binom{k}{t}\binom{n-k}{t}.
\]
For each $0\le t\le h$,
\[
\binom{k}{t}\binom{n-k}{t}\le n^{2t}\le n^{2h}.
\]
Therefore
\[
\Prb\bigl(|S_1\cup S_2|<k+h+1\bigr)
\le \frac{(h+1)n^{2h}}{\binom{n}{k}}.
\]
Applying the union bound over the $\binom{h}{2}$ pairs gives
\[
\Prb\!\bigl(\exists\,1\le i<i'\le h:|S_i\cup S_{i'}|<k+h+1\bigr)
\le \binom{h}{2}\frac{(h+1)n^{2h}}{\binom{n}{k}},
\]
which proves the claim.
\end{proof}

Combining this support estimate with coordinate cancellation gives the large-$k$ bound.

\begin{lemma}\label{lem:eps_large}
For every fixed integer $h\ge 2$ and all sufficiently large $n$, the exceptional-tuple fraction $\epsilon_h$ in~\eqref{eq:exc} satisfies
\[
\epsilon_h = O_{h,\lambda}\!\left(\frac{n^{2h}}{\binom{n}{k}}\right).
\]
\end{lemma}
\begin{proof}
Let $u_1,\ldots,u_h\in\Omega_k$ and $\alpha_1,\ldots,\alpha_h\in\F_q^*$ be chosen independently and uniformly at random. Put $\tilde{u}_i=\alpha_i u_i$ and $S_i=\supp(\tilde{u}_i)=\supp(u_i)$. The supports $S_1,\ldots,S_h$ are independent and uniformly distributed in $\binom{[n]}{k}$.

We first record the distributional fact used below. Fix a support $S\in\binom{[n]}{k}$ and let $j=\min S$. A normalized vector supported on $S$ is uniquely determined by its coordinates in $S\setminus\{j\}$, while its $j$-th coordinate equals $1$. Hence the map
\[
\left\{u\in(\F_q^*)^S:u_j=1\right\}\times\F_q^*
\longrightarrow (\F_q^*)^S,
\qquad (u,\alpha)\longmapsto \alpha u,
\]
is a bijection. It follows that, conditional on $S_i$, the coordinates of $\tilde{u}_i$ on $S_i$ are independent and uniform on $\F_q^*$, and the corresponding families for different $i$ are independent.

The event defining $\mathcal{E}_h$ is invariant under independent nonzero rescaling of the vectors. Therefore
\[
(u_1,\ldots,u_h)\in\mathcal{E}_h
\]
if and only if there exists $a=(a_1,\ldots,a_h)\in\F_q^h$ with $\wt(a)\ge 2$ such that
\[
\wt\!\left(\sum_{i=1}^h a_i\tilde{u}_i\right)\le k.
\]

Let $\Phi_h$ be the event that $|S_i\cup S_{i'}|<k+h+1$ for some $1\le i<i'\le h$. By Lemma~\ref{lem:small_union},
\[
\Prb(\Phi_h)=O_h\!\left(\frac{n^{2h}}{\binom{n}{k}}\right).
\]

Fix a realization of $(S_1,\ldots,S_h)$ outside $\Phi_h$ and fix $a\in\F_q^h$ with $\wt(a)\ge2$. Put
\[
y=\sum_{i=1}^h a_i\tilde{u}_i,
\qquad
U=\bigcup_{i\in\supp(a)}S_i.
\]
Since $|\supp(a)|\ge2$ and $\Phi_h$ does not occur, $|U|\ge k+h+1$. Conditional on the supports, the coordinates $(y_l)_{l\in U}$ are mutually independent. For each $l\in U$, choose $i_0\in\supp(a)$ with $l\in S_{i_0}$. Conditional on all coordinates $\tilde{u}_{i,l}$ with $i\ne i_0$, the entry $\tilde{u}_{i_0,l}$ is uniform on $\F_q^*$, and $a_{i_0}\ne0$. Thus
\[
\Prb(y_l=0\mid S_1,\ldots,S_h)\le \frac{1}{q-1}.
\]
Since $\supp(y)\subseteq U$, the event $\wt(y)\le k$ implies that at least $|U|-k\ge h+1$ coordinates of $y$ vanish. Hence, by the union bound and conditional independence,
\[
\Prb(\wt(y)\le k\mid S_1,\ldots,S_h)
\le \binom{|U|}{h+1}(q-1)^{-(h+1)}
\le \binom{n}{h+1}(q-1)^{-(h+1)}.
\]
There are at most $q^h$ choices for $a$. Therefore, using $q/(q-1)\le2$ and $1/q\le 2\lambda/\binom{n}{k}$ for all sufficiently large $n$,
\[
\Prb\bigl((u_1,\ldots,u_h)\in\mathcal{E}_h\mid S_1,\ldots,S_h\bigr)
\le q^h\binom{n}{h+1}(q-1)^{-(h+1)}
=O_{h,\lambda}\!\left(\frac{n^{h+1}}{\binom{n}{k}}\right)
=O_{h,\lambda}\!\left(\frac{n^{2h}}{\binom{n}{k}}\right).
\]
Taking expectations and combining this estimate with the bound for $\Prb(\Phi_h)$ proves
\[
\epsilon_h
\le \Prb(\Phi_h)+\Prb(\mathcal{E}_h\cap\Phi_h^c)
=O_{h,\lambda}\!\left(\frac{n^{2h}}{\binom{n}{k}}\right).
\]
\end{proof}

Combining Lemmas~\ref{lem:eps_small} and~\ref{lem:eps_large} yields a single bound on $\epsilon_h$ across all $1\le k\le n/2$ that absorbs any fixed polynomial power $k^\nu$ ($\nu\ge 0$).

\begin{lemma}\label{lem:eps_unified}
For fixed integers $h\ge 2$ and $\nu\ge 0$, and all sufficiently large $n$, the exceptional-tuple fraction $\epsilon_h$ in~\eqref{eq:exc} satisfies
\[
k^\nu\epsilon_h = O_{h,\nu,\lambda}\!\left(\frac{1}{n}\right).
\]
\end{lemma}
\begin{proof}
Set $k_0=2h+\nu+1$. For $1\le k<k_0$, Lemma~\ref{lem:eps_small} gives
\[
k^\nu\epsilon_h \le \binom{h}{2}\frac{k^{\nu+2}}{n} \le \binom{h}{2}\frac{k_0^{\nu+2}}{n} = O_{h,\nu}\!\left(\frac{1}{n}\right).
\]
For $k_0\le k\le n/2$ and $n\ge 2k_0$, we have $\binom{n}{k}\ge\binom{n}{k_0}\asymp_{k_0} n^{2h+\nu+1}$ and $k^\nu\le n^\nu$. Lemma~\ref{lem:eps_large} then implies
\[
k^\nu\epsilon_h = O_{h,\lambda}\!\left(\frac{n^{2h+\nu}}{\binom{n}{k_0}}\right) = O_{h,\nu,\lambda}\!\left(\frac{1}{n}\right). \qedhere
\]
\end{proof}

\subsubsection{Convergence of the Factorial Moments}\label{sec:fact_conv}
The preceding estimates now give the desired convergence of every fixed factorial moment.

\begin{proposition}\label{prop:fact_conv}
Let $(n,k,q)$ be a sequence of parameters with $n\to\infty$, $1\le k\le n/2$, and $q$ a prime power satisfying~\eqref{eq:regime}. Then $\E[(X)_r]\to\lambda^r$ for every fixed integer $r\ge 1$.
\end{proposition}
\begin{proof}
For each fixed $r\ge1$, decompose the factorial moment according to span dimension:
\[
\E[(X)_r]=\sum_{h=1}^r T_h.
\]
If $r\ge2$, then $T_1=0$, because a one-dimensional subspace contains a unique normalized vector. Combining~\eqref{eq:fact_decomp} with Lemmas~\ref{lem:T_dep} and~\ref{lem:T_indep} gives
\begin{equation}\label{eq:sandwich}
(1-\epsilon_r)(1-\eta)\mu_k^r
\le \E[(X)_r]
\le \mu_k^r+\sum_{h=2}^{r-1}\binom{r}{h}\mu_k^h\epsilon_h\Delta_h^{r-h}.
\end{equation}
For $2\le h\le r-1$, Lemma~\ref{lem:subspace_min} gives
\[
\Delta_h=\binom{hk}{h-1}\le(hk)^{h-1}.
\]
Taking $\nu=(h-1)(r-h)$ in Lemma~\ref{lem:eps_unified} yields
\[
\epsilon_h\Delta_h^{r-h}=O_{h,r,\lambda}(1/n)=o(1).
\]
Moreover, $\epsilon_1=0$, and Lemma~\ref{lem:eps_unified} with $\nu=0$ gives $\epsilon_r=O_{r,\lambda}(1/n)=o(1)$ for $r\ge2$. By Lemma~\ref{lem:mu_eta}, $\mu_k\to\lambda$ and $\eta=o(1)$. Hence both sides of~\eqref{eq:sandwich} converge to $\lambda^r$. For $r=1$, \eqref{eq:sandwich} reduces to $(1-\eta)\mu_k\le\E[X]\le\mu_k$, which likewise converges to $\lambda$.
\end{proof}

\subsection{Proofs of the Main Theorem and Matrix Corollary}\label{sec:completion}
\begin{proof}[Proof of Theorem~\ref{thm:main}]
By the duality reduction at the start of Section~\ref{sec:proofs}, we may assume $1\le k\le n/2$. By Proposition~\ref{prop:fact_conv}, we have $\E[(X)_r]\to\lambda^r$ for every fixed integer $r\ge 1$. Lemma~\ref{lem:brun} then implies $\Prb(X=j)\to e^{-\lambda}\lambda^j/j!$ for every fixed integer $j\ge 0$. Since $Z(\rowspace(G))=Z_G$ whenever $\rank(G)=k$, Lemma~\ref{lem:rand_mat}(c) gives $\Prb(Z(\mathcal{C})=j)=\Prb(Z_G=j\mid\rank(G)=k)$. Applying Lemma~\ref{lem:prob_comp}(c) and~(d), \eqref{eq:rank_def} (since $k-1-n\le -2$ and $q\to\infty$), and~\eqref{eq:z_eq_x} yields
\begin{align*}
|\Prb(Z(\mathcal{C})=j)-\Prb(X=j)|
&\le |\Prb(Z(\mathcal{C})=j)-\Prb(Z_G=j)| + |\Prb(Z_G=j)-\Prb(X=j)| \\
&\le \Prb(\rank(G)<k) + \Prb(Z_G\ne X) = o(1).
\end{align*}
Thus~\eqref{eq:poisson_limit} holds, and setting $j=0$ gives $\Prb(\mathcal{C}\text{ is MDS})\to e^{-\lambda}$.
\end{proof}

\begin{proof}[Proof of Corollary~\ref{cor:matrix}]
We now return to the original range $1\le k<n$. Let $G$ be a random $k\times n$ matrix whose entries are chosen independently and uniformly at random from $\F_q$, and set $G_1=G_{[k]}$. By Lemma~\ref{lem:rand_mat}(c), we may take $\mathcal{C}=\rowspace(G)$ conditional on $\rank(G)=k$. Let $H$ be the event that $[k]$ is an information set of $\mathcal{C}$. Every $[n,k]$ linear code having $[k]$ as an information set admits a unique systematic generator matrix $[I_k\mid A]$ with $A\in\F_q^{k\times(n-k)}$. Thus $A\mapsto\mathcal{C}_A:=\rowspace([I_k\mid A])$ is a bijection from $\F_q^{k\times(n-k)}$ onto the set of $[n,k]$ linear codes for which $[k]$ is an information set. Therefore the distribution of $\mathcal{C}_A$ coincides with the conditional distribution of $\mathcal{C}$ given $H$.

Because $\binom{n}{k}\ge n$ and $\binom{n}{k}/q\to\lambda$, we have $q\to\infty$. By Lemma~\ref{lem:rand_mat}(b) (with $m=t=k$) and~(c), we have $\Prb(\rank(G_1)<k)\le\sum_{i=0}^{k-1}q^{i-k}\le 1/(q-1)$ and $\Prb(\rank(G)<k)\le 2q^{k-1-n}\le 2q^{-2}$. By the definition of an information set and Lemma~\ref{lem:rand_mat}(c),
\[
\Prb(H^c) = \Prb(\rank(G_1)<k\mid\rank(G)=k) \le \frac{\Prb(\rank(G_1)<k)}{1-\Prb(\rank(G)<k)} \le \frac{1/(q-1)}{1-2q^{-2}} = o(1).
\]
In particular, $\Prb(H)>0$ for all sufficiently large $n$. By Lemma~\ref{lem:prob_comp}(d), for every fixed integer $j\ge 0$,
\[
|\Prb(Z(\mathcal{C})=j)-\Prb(Z(\mathcal{C}_A)=j)| = |\Prb(Z(\mathcal{C})=j)-\Prb(Z(\mathcal{C})=j\mid H)| \le \Prb(H^c) = o(1).
\]
Theorem~\ref{thm:main} then implies $Z(\mathcal{C}_A)\xrightarrow{d}\mathrm{Poisson}(\lambda)$.

Because $[I_k\mid A]_{[k]}=I_k$, we have $[k]\notin\mathcal{B}(\mathcal{C}_A)$. Each $S\in\binom{[n]}{k}\setminus\{[k]\}$ corresponds bijectively to the pair $(R,J)$ with $R=[k]\setminus S\subseteq[k]$, $J=\{l-k:l\in S\setminus[k]\}\subseteq[n-k]$, and $w=|R|=|J|\ge 1$. Expanding along the $k-w$ standard basis columns indexed by $S\cap[k]$ gives
\[
\det([I_k\mid A]_S) = \pm\det(A_{R,J}),
\]
where $A_{R,J}$ is the $w\times w$ submatrix of $A$ on rows $R$ and columns $J$. Since $\rank([I_k\mid A]_S)<k$ if and only if $\det([I_k\mid A]_S)=0$, the count $Z(\mathcal{C}_A)$ equals the number of singular square submatrices of $A$. Taking $j=0$ shows that $A$ is super-regular with probability tending to $e^{-\lambda}$.
\end{proof}

\section{Conclusion}\label{sec:conclusion}
We proved that the number of non-information sets of a uniformly random $[n,k]$ linear code converges to $\mathrm{Poisson}(\lambda)$, and hence that the MDS probability tends to $e^{-\lambda}$ for every rate $1\le k<n$ (Theorem~\ref{thm:main}). This resolves the conjecture of Appuswamy et al.~\cite{appuswamy2026}. The same result gives the Poisson limit for singular square submatrices and the super-regularity probability of random matrices (Corollary~\ref{cor:matrix}); for $n=2k$, it settles their conjecture for random $k\times k$ matrices. A natural direction for future work is to extend the method to structured random ensembles, including random circulant matrices and random generator matrices with prescribed zero entries.

\section*{Acknowledgements}
During the preparation of this manuscript, the author used OpenAI’s ChatGPT to assist with
exploratory discussions, checking some of the main proofs, and improving the exposition.

\end{document}